\documentclass[aps,prb, superscriptaddress,reprint,amsmath,longbibliography]{revtex4-2}
\usepackage{graphicx}
\usepackage{amssymb}

\usepackage{hyperref}
\hypersetup{pdfstartview=FitH,pdfpagemode=UseOutlines,colorlinks,
citecolor=blue,linkcolor=blue,urlcolor=blue}

\begin{document}
\title{Moiré Replica Bands in WSe\texorpdfstring{$_2$}{₂}/WS\texorpdfstring{$_2$}{₂} from a Multi-Orbital Tight-Binding Model of WSe\texorpdfstring{$_2$}{₂} and WS\texorpdfstring{$_2$}{₂} Monolayers}

\author{Dario Rossi}
    \email[]{dario.rossi@etik.com}
    \affiliation{Department of Theoretical Physics, University of Geneva, Quai Ernest-Ansermet 24, 1211 Geneva, Switzerland}
    \affiliation{Geneva Quantum Center, University of Geneva, 1211 Geneva, Switzerland}
\author{Gianmarco Gatti}
    \affiliation{Department of Quantum Matter Physics, University of Geneva, Quai Ernest-Ansermet 24, 1211 Geneva, Switzerland}
    \affiliation{Geneva Quantum Center, University of Geneva, 1211 Geneva, Switzerland}
\author{Felix Baumberger}
    \affiliation{Department of Quantum Matter Physics, University of Geneva, Quai Ernest-Ansermet 24, 1211 Geneva, Switzerland}
    \affiliation{Geneva Quantum Center, University of Geneva, 1211 Geneva, Switzerland}
    \affiliation{Swiss Light Source, Paul Scherrer Institute, CH-5232 Villigen, Switzerland}
\author{Louk Rademaker}
	\affiliation{Department of Quantum Matter Physics, University of Geneva, Quai Ernest-Ansermet 24, 1211 Geneva, Switzerland}
    \affiliation{Geneva Quantum Center, University of Geneva, 1211 Geneva, Switzerland}
    \affiliation{Lorentz Institute for Theoretical Physics, Leiden University, PO Box 9506, 2300 Leiden, The Netherlands}
\date{\today}

\begin{abstract}
    Moir\'e superlattices of transition metal dichalcogenide (TMD) heterobilayers host replica bands that are directly observable with angle-resolved photoemission spectroscopy (ARPES), offering a window into the moir\'e potential that underpins the correlated physics of these systems. Interpreting these features requires both an accurate description of the constituent layers and an understanding of how the moir\'e potential changes band energies and spectral weights. We develop a multi-orbital tight-binding framework for WSe$_2$/WS$_2$ heterobilayers, that combines monolayer WSe$_2$ and WS$_2$ with moir\'e bilayer observables. Starting from an $11$-orbital tight-binding model for the constituent monolayers, we fit its parameters to ARPES data using a constrained optimization, which results in an improved monolayer WSe$_2$ and WS$_2$ tight-binding model. The orbital detail in the resulting bands is fundamental for the inter-layer coupling and the study of moir\'e replicas. We characterize the effect of the moir\'e potential on the energy bands on a simple parabolic 1D model, using a set of observables which can be extracted from ARPES measurements. We confirm the scaling in a 2D parabolic model and study the effect of the moir\'e potential phase and also of the twist angle between the layers. This work provides the numerical and theoretical foundation for the complementary experimental study of WSe$_2$/WS$_2$ heterobilayers by Gatti \textit{et al.}~\cite{gatti_companion}.
\end{abstract}

\maketitle

\section{Introduction}

Moir\'e superlattices formed by stacking two-dimensional (2D) materials with a small lattice mismatch and/or twist angle have opened a rich platform for engineering electronic band structures. Among these, heterobilayers of semiconducting transition metal dichalcogenides (TMDs) such as WSe$_2$ and WS$_2$ are of particular interest~\cite{wu_hubbard_2018,zhang_electronic_2021,vitale_flat_2021}. The moir\'e periodicity folds the Brillouin zone (BZ) into a mini-Brillouin zone (mBZ), and the corresponding moir\'e potential couples states in neighboring mBZs, giving rise to replica bands-side-bands that inherit spectral weight from the main band. These moir\'e-induced features are directly accessible to angle-resolved photoemission spectroscopy (ARPES), which probes the single-particle spectral function and can therefore reveal the moir\'e potential amplitude $V$ and phase $\phi$~\cite{gatti_flat_2023}. However, extracting these parameters from ARPES data requires a quantitative theoretical framework that connects the experimental observables -- side-band intensities, gaps, and crossings -- to the underlying moiré flat band models.

A faithful description of TMD heterobilayers must account for several intertwined ingredients: the single-layer band structure including spin-orbit coupling (SOC), the inter-layer hybridization, and the moir\'e potential itself. First-principles calculations based on density functional theory (DFT) can provide monolayer band structures, but the large moir\'e unit cells make direct DFT calculations computationally impractical. Continuum models based on $\mathbf{k}\!\cdot\!\mathbf{p}$ theory~\cite{wu_hubbard_2018,angeli__2021} efficiently capture moir\'e effects near high-symmetry points but discard the orbital composition of bands, which is essential for a realistic description of ARPES matrix elements and inter-layer coupling. Tight-binding (TB) models offer a compromise: they retain orbital information while being computationally tractable for moir\'e-scale systems~\cite{vitale_flat_2021,rostami_layer_2019}.

In this work we develop a multi-orbital TB framework for WSe$_2$/WS$_2$ heterobilayers based on a new description of WSe$_2$ and WS$_2$ monolayers. Our method is designed to bridge monolayer ARPES data with moir\'e bilayer observables. For the single-layer description we start from the $11$-orbital TB model of Fang \textit{et al.}~\cite{fang_ab_2015}, which includes five $d$ orbitals of the transition metal and three $p$ orbitals for each chalcogen atom, with SOC included on both species~\cite{roldan_momentum_2014}. The $43$ parameters of this model are fitted to monolayer ARPES data using a constrained optimization that enforces physical priors -- orbital content at high-symmetry points, proximity to DFT-derived parameters, and minimum at the $K$-point of the conduction band. Our new TB parameters provide an improved description of the ARPES data and correctly represent the orbital content and band crossings near the $M$ point. With the correct monolayer band structure in hand, we construct the moir\'e bilayer Hamiltonian by introducing inter-layer hopping and a moir\'e potential that couples states separated by moir\'e reciprocal lattice vectors. We give a description of the inter-layer coupling, both for parallel (P) and antiparallel (AP) stacking configurations, which differ in their symmetry properties and in the alignment of the spin-valley-locked $K$ valleys~\cite{angeli__2021,rademaker_spin-orbit_2022}. Finally, we define and derive observables -- accessible to ARPES experiments -- which allow for the identification of the moir\'e potential parameters: its amplitude $V$ and phase $\phi$, with the orbital definition of the bands allowing for distinct potentials acting on out-of-plane and in-plane orbitals.

To gain physical insight into how moir\'e parameters manifest in ARPES spectra, we first solve a minimal 1D model analytically, treating the moir\'e potential perturbatively. We derive scaling relations for a set of observables: the gap opening, side-band displacement, and side-band spectral weight as functions of $V$. These results are then extended to a single-parabolic-band 2D model, where we compute the moir\'e band structure and the simulated ARPES intensity maps. By systematically varying $V$, $\phi$, and the twist angle, we identify which experimental observables constrain each moir\'e parameter, paving the way for a procedure to quantitatively extract them from ARPES data. The present work provides the theoretical foundation for the complementary experimental study of moir\'e bands in WSe$_2$/WS$_2$ heterobilayers by Gatti \textit{et al.}~\cite{gatti_companion}.

The paper is organized as follows. In Sec.~\ref{sec:monolayer} we detail the TB model for monolayer WSe$_2$ and WS$_2$, the fitting procedure including all constraints, and the resulting band structures and orbital compositions. Section~\ref{sec:bilayer} describes the construction of the moir\'e bilayer Hamiltonian: inter-layer coupling for P and AP stacking, the moir\'e potential, and the full coupled Hamiltonian. In Sec.~\ref{sec:moire_results} we present a set of observables which can be extracted from ARPES experiments and are susceptible to the moir\'e structure of the bands. We start from a 1D model to first derive the analytical dependence, then pass to the 2D moir\'e band structure, and finally to the role of the inter-layer twist angle. We discuss the implications and limitations of our approach in Sec.~\ref{sec:discussion}. 

\section{Monolayer Tight-Binding Models} \label{sec:monolayer}

\begin{figure*}[!t]
	\centering
	\includegraphics[width=\linewidth]{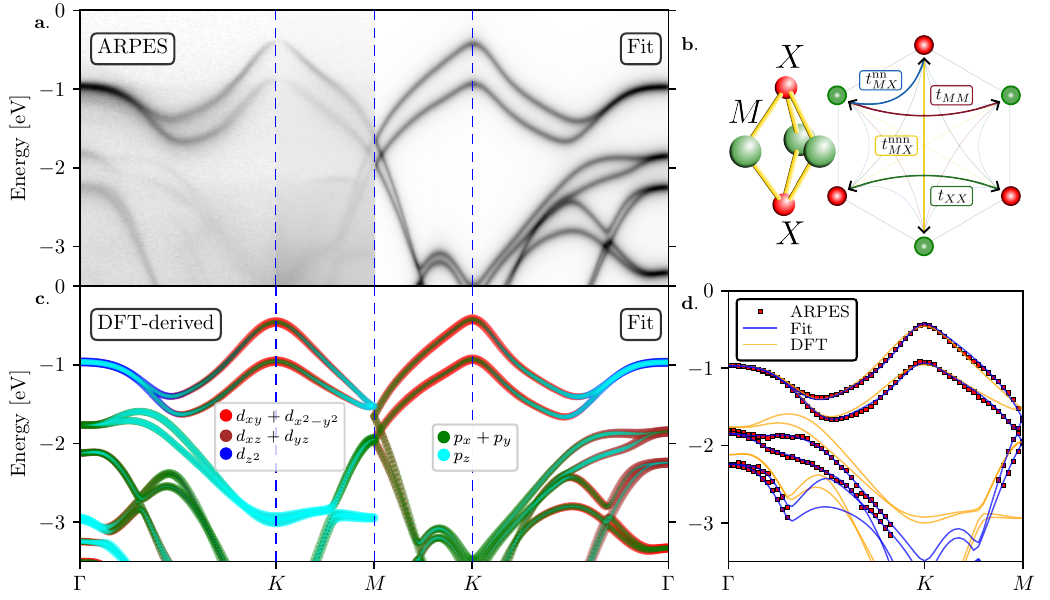}
	\caption{\textbf{a.} \textbf{WSe$_\mathbf{2}$} top valence bands measured by ARPES (left) and computed with the fitted tight-binding parameters (right). \textbf{c.} Orbital occupations of the monolayer bands obtained from DFT-derived parameters (left) \cite{fang_ab_2015} and from our fitted parameters (right), with color coding indicating the dominant orbital character. \textbf{b.} Crystal structure of a monolayer TMD together with a schematic unit cell showing the tight-binding hoppings included in the model: on-site energies, metal--metal (M--M) and chalcogen--chalcogen (X--X) first-nearest-neighbor hoppings, and metal--chalcogen (X--M) first- and second-nearest-neighbor hoppings~\cite{fang_ab_2015}. \textbf{d.} Comparison between ARPES data, DFT-derived bands, and fitted tight-binding bands along the $\Gamma$--$K$--$M$ path.}
	\label{fig:monolayerWSe2}
\end{figure*}

An accurate description of the constituent monolayers is the necessary starting point for modeling the moir\'e bilayer. This section presents the multi-orbital tight-binding model for monolayer WSe$_2$ and WS$_2$, the fitting procedure used to determine its parameters from monolayer ARPES data, and the resulting band structures and orbital compositions. The fitted monolayer parameters serve as the foundation for the discussion of the bilayer Hamiltonian in Sec.~\ref{sec:bilayer} and the extraction of the moir\'e potential in Ref.~\cite{gatti_companion}.

\subsection{Tight-Binding Model}

Accurately describing the orbital composition of the bands is essential for the bilayer problem, because inter-layer coupling and ARPES matrix elements depend sensitively on the orbital character (see Sec.~\ref{sec:bilayer}). We adopt the \emph{ab initio} tight-binding model of Fang \textit{et al.}~\cite{fang_ab_2015} as our starting point. This model is derived from the Wannierization of DFT bands and includes five $d$ orbitals of the transition metal (M) and three $p$ orbitals of each of the two chalcogen atoms (X) in the unit cell (see Fig.~\ref{fig:monolayerWSe2}b), for a total of $11$ orbitals per spin species. The simpler three-$d$-orbital model of Liu \textit{et al.}~\cite{liu_three-band_2013} does not capture the full spin-orbit-coupling (SOC) splitting of the bands, highlighting the importance of including the chalcogen $p$ orbitals. Each monolayer is described in the orbital basis

\begin{equation} \label{eq:orbital_basis}
	\begin{split}
		\hat{\phi}^\dagger_{eo}=[&\hat{d}^{\text{o}\dagger}_{xz},
		\hat{d}^{\text{o}\dagger}_{yz},
		\hat{p}^{\text{o}\dagger}_{z},
		\hat{p}^{\text{o}\dagger}_{x},
		\hat{p}^{\text{o}\dagger}_{y},\\
		&\hat{d}^{\text{e}\dagger}_{z^2},
		\hat{d}^{\text{e}\dagger}_{xy},
		\hat{d}^{\text{e}\dagger}_{x^2-y^2},
		\hat{p}^{\text{e}\dagger}_{z},
		\hat{p}^{\text{e}\dagger}_{x},
		\hat{p}^{\text{e}\dagger}_{y}
		]
	\end{split}
\end{equation}
where even (e) and odd (o) refers to the behavior under mirror symmetry $z\to-z$. This splits the $d$-orbitals in groups of two odd and three even orbitals. The $p$-orbitals of the two chalcogens are combined into linear combinations that diagonalize the mirror symmetry, as detailed in Ref.~\cite{fang_ab_2015}. The Hamiltonian retains on-site orbital energies, all nearest-neighbor metal--metal ($t_{MM}$) and chalcogen--chalcogen hoppings ($t_{XX}$), and nearest- and next-nearest-neighbor metal--chalcogen hoppings ($t_{MX}$), as sketched in Fig.~\ref{fig:monolayerWSe2}b. Spin-orbit coupling (SOC) is included on both the metal and chalcogen sites following Ref.~\cite{roldan_momentum_2014}. Exploiting all monolayer symmetries, the Hamiltonian contains $43$ independent parameters: $7$ on-site orbital energies, $33$ hopping amplitudes, $1$ global energy offset, and $2$ SOC parameters.

\begin{figure*}[!t]
	\centering
	\includegraphics[width=\linewidth]{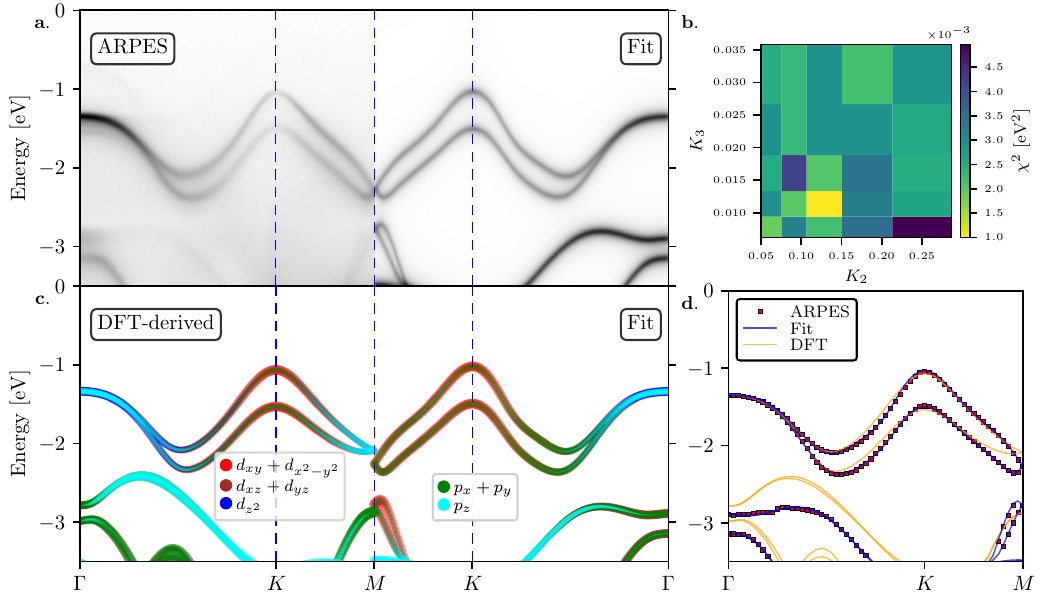}
	\caption{\textbf{a.} \textbf{WS$_\mathbf{2}$} top valence bands measured by ARPES (left) and computed with the fitted tight-binding parameters (right). \textbf{c.} Orbital occupations of the monolayer bands obtained from DFT-derived parameters (left) \cite{fang_ab_2015} and from our fitted parameters (right). \textbf{b.} $\chi^2$ of the fit evaluated as a function of the constraint weights $k_2$ and $k_3$ of the orbital-content constraints $\mathcal{C}_2$ and $\mathcal{C}_3$, showing the sensitivity of the optimization to these constraints. \textbf{d.} Comparison between ARPES data, DFT-derived bands, and fitted tight-binding bands along the $\Gamma$--$K$--$M$ path.}
	\label{fig:monolayerWS2}
\end{figure*}

We start from the $11$-orbital model with the DFT-derived tight-binding parameters of Ref.~\cite{fang_ab_2015}, and subsequently improve these parameters by fitting the observed ARPES monolayer bands. The experimental bands (shown in the left side of Fig.~\ref{fig:monolayerWSe2}a and~\ref{fig:monolayerWS2}a for WSe$_2$ and WS$_2$, respectively) are reproduced from Ref.~\cite{gatti_companion}.

Note that the SOC matrix elements are not given explicitly in the original $11$-orbital TB model of Ref.~\cite{fang_ab_2015}; the complete form using Clebsch-Gordan coefficients can be found in Ref.~\cite{roldan_momentum_2014}, paying attention to the different basis convention used there. Including spin, the full Hamiltonian acts on a $22$-orbital basis: the $11$ orbitals of Eq.~\eqref{eq:orbital_basis} for each spin projection.
The value of the two SOC parameters can be directly read off from spin splittings at $K$, and as such we decided to keep the SOC parameters fixed to the DFT-derived values of Ref.~\cite{roldan_momentum_2014}. That is, $\lambda_{W} = 0.287$\,eV , $\lambda_{Se} = 0.247$\,eV and $\lambda_{S} = 0.056$\,eV. Given that the orbital occupation ($\beta$, defined below) at $K$ yields mostly $p$ orbitals with angular momentum $m_z=1$ ($p_1$) and $d$ orbitals with angular momentum $m_z=2$ ($d_2$), the spin splitting at $K$ in first approximation reads $\Delta_K=2\lambda_W\beta_{d_2}+\lambda_{Se/S}\beta_{p_1}$.

\subsection{Monolayer Fitting Procedure} 

The procedure we use for fitting the observed ARPES bands consists in the minimization of a function of the tight-binding parameters $\mathcal{F}(\mathbf{p})$, where ${\bf p}$ is the vector of parameters, which involves a combination of a $\chi^2$ test comparing the bands' energy distance from the experimental ones, and a set of physical constraints. For the ARPES energy bands we use a set of momentum values in the cut $\Gamma$--$K$--$M$ as shown in Figs.~\ref{fig:monolayerWSe2} and \ref{fig:monolayerWS2}, with a variable number of bands detected in the experiment (panel d of both figures). For any set of tight-binding parameters $\mathbf{p}$ we compute the energy bands of our model for the same momentum values. The $\chi^2$ part of the minimizing function then reads
\begin{equation}
    \chi^2(\mathbf{p})=\sum_n\frac{1}{N_n}\sum_{\mathbf{k}}\left(\epsilon^\text{ARPES}_n(\mathbf{k})-\epsilon^\mathbf{p}_n(\mathbf{k})\right)^2
\end{equation}
where the sum over $\mathbf{k}$ includes all the considered momentum points and the sum over $n$ includes all the available energy bands. The normalization constant $N_n$ is the number of $\mathbf{k}$ points in each band $n$. 

The function we minimize then reads
\begin{equation}
    \mathcal{F}(\mathbf{p})=\chi^2(\mathbf{p}) + \sum_sK_s\mathcal{C}_s(\mathbf{p})
\end{equation}
where we include a set of physical constraints $\mathcal{C}_s$ with their corresponding weights $K_s$. Since we are fitting a $22$-band model with only two to six available valence bands from experiments, the minimization can converge to many different solutions. With the use of these constraints we force the final set of parameters to reflect certain physical properties of the bands, such as orbital contents.

As first constraint we use a distance measure in parameter space to the origin which we take to be the DFT-derived tight-binding parameters reported in \cite{fang_ab_2015} and shown in Fig.~\ref{fig:monolayerWSe2}c. This constraint is useful to reduce the available parameter space. Formally,
\begin{equation}
    \mathcal{C}_1(\mathbf{p})=\frac{1}{N_p}\sum_{i=1}^{N_p} \left\vert\frac{p_i^\text{DFT}-p_i}{p_i^\text{DFT}}\right\vert
\end{equation}
In this constraint we take into account all parameters except the energy offset. 

Another important quantity that we can constrain is the orbital content of some bands at the high symmetry points. The ability to consider single orbital contributions is one of the strengths of the model we consider in this paper. In particular, we know that the top valence band will feature mostly out-of-plane orbitals (OPO) at $\Gamma$ and in-plane orbitals (IPO) at $K$. Comparison with WSe$_2$/WS$_2$ heterobilayer ARPES measurements~\cite{gatti_companion} allows us to establish that the orbital content at $M$ will not feature orbitals which play a role in the inter-layer coupling (ICO), given the invariance between single layer and bilayer measured energies. The orbital content of a band $\epsilon_n(\mathbf{k})$ can be extracted from the corresponding eigenvector $v_\mathbf{k}$. We use the notation $\beta_\mathbf{k}(\mathbf{p},n,o)=\vert v_\mathbf{k}(\mathbf{p},n,o)\vert^2$ to denote the orbital occupation of the orbital $o$ in the $n$ band for momentum $\mathbf{k}$.

We realize these general requirements in the form of three constraints: at $M$, $\Gamma$ and $K$. The ARPES measurements\cite{gatti_companion} show that the top valence bands at $M$ are the same in the moiré bilayer as in the monolayers. This suggests that the orbital content of these bands cannot include inter-layer coupling orbitals (ICO). We therefore penalize ICO at $M$,
\begin{equation}
    \mathcal{C}_2(\mathbf{p}) = \sum_{n\in \text{TVB}_X}\left\vert\sum_{o\in\text{ICO}} \beta_M(\mathbf{p},n,o)\right\vert ,
\end{equation}
where TVB$_X$ refers to the four highest valence bands in WSe$_2$ at $M$, and the two highest valence bands for WS$_2$. In both materials the shape and the orbital content of the bands at $M$ is where we notice the most difference from the DFT-derived bands, so this constraint plays an important role in the final result of the minimization. The ICO are $\hat{p}^{\text{o}\dagger}_{z},\hat{d}^{\text{e}\dagger}_{z^2},\hat{p}^{\text{e}\dagger}_{z}$, for both spin species.

\begin{figure*}[t]
    \centering
    \includegraphics[width=\linewidth]{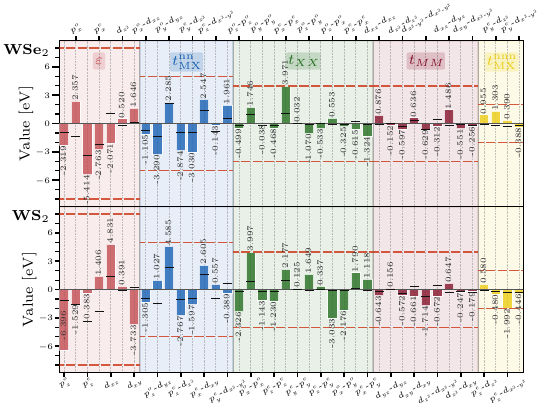}
    \caption{Full set of fitted tight-binding parameters for WSe$_2$ (top panel) and WS$_2$ (bottom panel). For each parameter we also report the corresponding DFT-derived value taken from Ref.~\cite{fang_ab_2015} (black line). Parameters are divided in different categories described in the text. For each category we also show the boundary (dashed red line) used in the minimization. The hopping parameters are the same reported in Fig.~\ref{fig:monolayerWSe2}b.}
    \label{fig:parametersMonolayer}
\end{figure*}

For the orbital occupation at $\Gamma$ and $K$, we constrain the final parameters to maintain the specific orbital occupation of the DFT-derived bands of Fang. \textit{et al.} \cite{fang_ab_2015}, namely $p_z^{\text{e}}$ and $d_{z^2}$ at $\Gamma$, and $p_1^{\text{e}}=-\frac{1}{\sqrt{2}}(p_x^{\text{e}}+ip_y^{\text{e}})$ and $d_2=\frac{1}{\sqrt{2}}(d_{x^2-y^2}+id_{xy})$ at $K$. This results in the following constraint,
\begin{equation} \label{eq:C3}
\begin{split}
    \mathcal{C}_3(\mathbf{p}) &= \sum_{n\in \text{TVB}_2} \sum_{o\in\{p_z^{\text{e}},d_{z^2} \}}\left\vert \text{DFT}_\Gamma(o) -  \beta_\Gamma(\mathbf{p},n,o)\right\vert \\
    &+ \sum_{n\in \text{TVB}_2} \sum_{o\in\{p_1^{\text{e}},d_2 \}}\left\vert \text{DFT}_K(o) -  \beta_K(\mathbf{p},n,o)\right\vert
\end{split}
\end{equation}
where with DFT$_\Gamma(o)$ and DFT$_K(o)$ we denote the orbital $o$ occupation at $\Gamma$ and $K$ of the DFT-derived bands, respectively.
In this case we consider the two top valence bands at both $\Gamma$, where they are degenerate, and $K$, where the SOC splitting is highest. 

We also impose two constraints on the conduction bands. These are milder since we do not have direct access to the shape of the conduction band from the ARPES experiment, but nevertheless we know it must satisfy some properties which help tilting the objective function $\mathcal{F}(\mathbf{p})$ towards physically-relevant results. We impose a constraint to make sure the minimum falls at the $K$ point, since both WSe$_2$ and WS$_2$ should have a direct band gap~\cite{zhao_evolution_2013}. Defining $k_\text{CBM}$ the momentum position of the conduction band minimum, the constraint in this case is just a binary condition
\begin{equation}
    \mathcal{C}_4(\mathbf{p}) = \begin{cases}
        0\quad \text{if }k_\text{CBM}(\mathbf{p})=K\\
        1\quad\text{otherwise}
    \end{cases}
\end{equation}

We also add a penalty constraint for the gap to vary from the DFT-derived values. This is needed since we are fitting only the top valence bands from ARPES, but the model yields the full $22$ bands. While we know that the gap computed from the DFT analysis is probably not a good representative of the real band gap, this helps avoiding non-physical situations with overly large or small gaps.
\begin{equation}
    \mathcal{C}_5(\mathbf{p}) = \vert \Delta_\text{DFT}-\Delta(\mathbf{p})\vert
\end{equation}

Finally, we add a weight multiplier $K_6$ to the high-symmetry points $\Gamma$, $K$ and $M$, to tilt the result into having more accuracy in these points. The code used to fit the bands, together with the experimental data, is openly available in the Yareta repository~\cite{rossi_yareta_2026}.

\subsection{Results and Discussion}

The DFT-derived tight-binding parameters of Ref.~\cite{fang_ab_2015} provide a reasonable description of the topmost valence bands at the $\Gamma$ and $K$ points for both WSe$_2$ (Fig.~\ref{fig:monolayerWSe2}) and WS$_2$ (Fig.~\ref{fig:monolayerWS2}). However, significant discrepancies arise near the $M$ point, where the DFT-based bands do not reproduce the experimental dispersions. In WSe$_2$ the ARPES data shows a clear band crossing close to $M$ that is absent in the DFT-derived model. In WS$_2$ the band shape at $M$ also deviates from experiment, though the disagreement is less dramatic than in WSe$_2$. A further related shortcoming of the DFT parametrization is the orbital content near $M$: the DFT bands predict a predominantly $p_z$ (out-of-plane) character, whereas comparison with bilayer ARPES measurements~\cite{gatti_companion} reveals no modification of the main bands upon stacking, implying a dominantly in-plane orbital composition (see Sec.~\ref{subsec:interlayer}). These discrepancies motivate the need for a systematic fitting procedure to adjust the tight-binding parameters.

Our fitting procedure yields a set of parameters for each monolayer that substantially improves the agreement with experiment. The fitted bands reproduce the measured valence-band dispersions along the full $\Gamma$--$K$--$M$ path, including the band crossing near $M$ in WSe$_2$ and the correct orbital composition at all three high-symmetry points. Panels d in the two figures overlay the DFT-derived bands, the fitted bands, and the ARPES data, showing that the fit brings the bands into quantitative agreement with experiment across the entire path.

To find the optimal values of the parameters, we explore a large parameter space for the constraints $K1$ to $K6$. What we look for is a set of parameters $\mathbf{p}$ which yields a good overlap with the ARPES energy bands while also complying with the various physical constraints. The sensitivity of the fit to the orbital-content constraints is illustrated in Fig.~\ref{fig:monolayerWS2}b, which maps $\chi^2$ as a function of the constraint weights $k_2$ and $k_3$. We see there is a clear minimum in the considered range.

We stress that the model has been fitted exclusively to valence-band ARPES data, since the conduction bands are not directly accessible in the ARPES measurements. The large parameter space of the $11$-orbital model makes it possible to fit the valence bands accurately with different sets of parameters, and the constraints $\mathcal{C}_4$ and $\mathcal{C}_5$ only ensure that the conduction band remains physically plausible (direct gap, of the correct order of magnitude). The resulting conduction bands should therefore be regarded as indicative rather than predictive. The full set of fitted tight-binding parameters for both materials, together with their DFT-derived counterparts are shown in Fig.~\ref{fig:parametersMonolayer}. The fit results and details of the calculation are reported in Appendix~\ref{app:monolayerParameters}.


\section{Moir\'e Bilayer Hamiltonian} \label{sec:bilayer}

With an accurate description of the orbitals in the monolayers, it is possible to assess in detail the form of the moir\'e bilayer Hamiltonian. The construction proceeds in three steps: defining the inter-layer coupling between the two TMD layers, introducing the moir\'e potential that couples states across mini-Brillouin zones, and combining these ingredients into the full Hamiltonian.

\subsection{Inter-layer Coupling} \label{subsec:interlayer}

\begin{figure*}[ht]
    \centering
    \includegraphics[width=\linewidth]{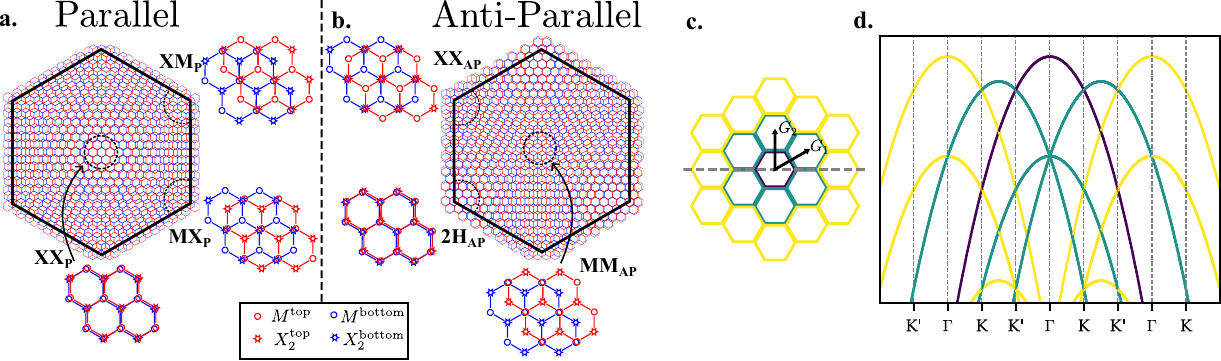}
    \caption{Moir\'e unit cells (black hexagons) of the WSe$_2$/WS$_2$ bilayer in the parallel (P, \textbf{a.}) and antiparallel (AP, \textbf{b.}) stacking configurations, with insets showing the local atomic registry at each high-symmetry site. In P the cell has a central XX$_P$ site (chalcogen on chalcogen) and two corners MX$_P$ / XM$_P$ that are interchanged by exchanging the two layers, giving $C_6$ rotational symmetry. In AP the central site is MM$_{AP}$ (metal on metal) and the three sites MM$_{AP}$, XX$_{AP}$ and 2H$_{AP}$ (center and two corners) are all inequivalent, leaving only $C_3$ symmetry. Red/blue markers distinguish metal ($M$) and chalcogen ($X$) atoms in the top and bottom layers (legend). \textbf{c.} The two moir\'e reciprocal vectors $\mathbf{G}_1$, $\mathbf{G}_2$ tile the plane into a honeycomb of mini-Brillouin zones. Different colors are used to identify the different shells of mBZs. \textbf{d.} The resulting replica structure for a parabolic $\Gamma$-valley, in the limit of vanishing moir\'e potential, showing the main band (purple) and its moir\'e side replicas (green and yellow); dashed lines mark the mini-BZ boundaries.}
    \label{fig:stacking}
\end{figure*}

The inter-layer coupling arises from the overlap of orbitals in the two layers. In a moir\'e heterobilayer, the local registry varies across the real space moir\'e unit cell, so the most general inter-layer hopping can also vary with position. In the effective Hamiltonian used here, we separate this moir\'e-periodic modulation from a background
inter-layer hopping: the former is represented by the moir\'e potential introduced below, while this subsection specifies the latter. Its amplitudes are independent of the moir\'e period, although the resulting band structure depends on the moir\'e geometry.

The two stacking configurations considered here are parallel (P) and antiparallel (AP). These labels describe the relative orientation of the layers; the labels XX, MX, and so forth identify local registries within the moir\'e unit cell (see Fig.~\ref{fig:stacking}). In P stacking, the center of the moir\'e cell is an $\text{XX}_P$ site, while its corners
are $\text{MX}_P$ and $\text{XM}_P$ sites. A $60^\circ$ rotation interchanges the two corner registries, and exchanging the layers maps $\text{MX}_P\leftrightarrow\text{XM}_P$. Thus, when layer exchange is a symmetry, the P stacking has an effective $C_6$ symmetry~\cite{angeli__2021}. This symmetry is exact for a twisted homobilayer but only approximate for a heterobilayer, whose two layers are inequivalent.

In AP stacking, the center of the moir\'e cell is an $\text{MM}_{AP}$ site, and the corners contain $\text{XX}_{AP}$ and $\text{2H}_{AP}$ sites. These corner registries are inequivalent: a $60^\circ$ rotation interchanges them and is therefore not a symmetry, whereas a $120^\circ$ rotation preserves the registry pattern. The AP stacking therefore has $C_3$ symmetry.

For each orbital channel $\alpha$, we use a finite-range, momentum-space parametrization of the background inter-layer hopping. In P stacking, this includes a momentum-independent contribution from directly overlapping sites and a shell of six symmetry-related off-site hopping vectors $\mathbf{e}_j$. In AP stacking, we retain a shell of three vectors $\boldsymbol{\delta}_j$ related by $120^\circ$ rotations. The resulting forms are
\begin{subequations} \label{subeq:interlayer_coupling}
    \begin{align}
        \mathrm{P}: \quad
        t^\alpha(\mathbf{k})
        &= w_1^\alpha
        + w_2^\alpha \sum_{j=1}^{6}
            e^{i\mathbf{k}\cdot\mathbf{e}_j},
        \label{subeq:parallel} \\
        \mathrm{AP}: \quad
        t^\alpha(\mathbf{k})
        &= w_3^\alpha \sum_{j=1}^{3}
            e^{i\mathbf{k}\cdot\boldsymbol{\delta}_j}.
    \end{align}
\end{subequations}

where $\mathbf{e}_j$ and $\mathbf{\delta}_j$ label the inter-layer hopping vectors for the P and AP cases, respectively. For P stacking, the six vectors $\mathbf{e}_j$ connect equivalent sites across the two layers with $60^\circ$ rotational symmetry, e.g., $\mathbf{e}_1=(a,0)$ with subsequent vectors obtained by $60^\circ$ rotations. For AP stacking, the three vectors $\mathbf{\delta}_j$ reflect the reduced $C_3$ symmetry, e.g., $\mathbf{\delta}_1=(0,-a/\sqrt{3})$ with $120^\circ$ rotations.

Because the orbitals involved in the inter-layer coupling have different spatial character, we treat metal ($d$) and chalcogenide ($p$) atoms independently. The dominant contribution comes from out-of-plane orbitals --- $p_z$ on chalcogenide sites and $d_{z^2}$ on transition metal sites --- as discussed in Sec.~\ref{sec:monolayer}. We therefore consider two orbital channels $\alpha \in \{d_{z^2}, p_z\}$, each with its own set of coupling parameters $w_1^\alpha$, $w_2^\alpha$, and $w_3^\alpha$. We consider the even and odd combinations of $p_z$ orbitals with the same parameters, even though the even combination is the highest occupied one in both monolayers close to $\Gamma$ in the top valence band. By comparison with the monolayer orbital occupations, we find that these orbitals primarily affect the top valence band near $\Gamma$, while leaving states at $K$ and $M$ essentially unchanged.

Despite this clear real space distinction, the consequences for momentum-resolved spectroscopies such as ARPES are surprisingly limited. Once the spin-valley locking at $K$ is taken into account, the two stackings yield the same band topology and the same energy--momentum dispersion along any monolayer high-symmetry cut: an ARPES experiment cannot distinguish P from AP. Resolving the stacking requires a probe that is sensitive to the inequivalent sites in real space, such as STM, where the local density of states directly reflects the different stacking environments.

\subsection{Moir\'e Potential} \label{subsec:moirePotential}

The last ingredient to add in our description is the effect of the moir\'e periodicity. When the two different BZs of the single layers are superimposed, the mismatch coming from different lattice parameters and/or a relative twist gives rise to the so-called mini-BZs (see Fig.~\ref{fig:stacking}b). We explain the emergence of side bands in moir\'e systems with a so-called moir\'e potential which couples neighboring mini-BZs, thus transferring some weight from the main band to the replica bands. The moir\'e potential can be described using the moir\'e reciprocal lattice vectors $\mathbf{G}_j$
\begin{equation}    \label{eq:moire_potential}
	V({\bf r})=\sum_{{\bf G}_j}V_j\exp[i{\bf G}_j\cdot {\bf r}]
\end{equation}
where the vectors $\mathbf{G}_j=\frac{4\pi}{\sqrt{3}\,a_\text{M}}\big(-\sin\frac{2\pi j}{6},\cos\frac{2\pi j}{6}\big)$ with $a_M$ the moir\'e lattice length, for an aligned heterobilayer. In the case of a twist angle between the layers, these vectors are twisted as well, as described in Sec.~\ref{subsec:twist}.
Since $V({\bf r})$ must be real and $C_3$ symmetric, we find $V_1 = V_3 = V_5$ and $V_2=V_4=V_6=V_1^{*}$ \cite{rademaker_spin-orbit_2022}. The moiré potential is thus defined by only two real parameters: the amplitude $V$ and phase $\phi$, defined as
\begin{align}
    V_1 = |V| e^{i \phi}.
\end{align}
In a multiorbital description, the moiré potential can have a distinct shape for in-plane and out-of-plane orbitals. In this paper we focus on the out-of-plane channel relevant near $\Gamma$ and denote its parameters simply by $(V,\phi)$.

For completeness, the layer-resolved model has the block form
\begin{equation}
  H_{\mathrm{full}}(\mathbf k)=
  \begin{pmatrix}
    H_{\mathrm{WSe_2}}(\mathbf k)&T(\mathbf k)\\
    T^{\dagger}(\mathbf k)&H_{\mathrm{WS_2}}(\mathbf k)
  \end{pmatrix},
  \label{eq:full_bilayer}
\end{equation}
where each layer block is expanded over moir\'e reciprocal vectors. With $22$ spin-orbitals per layer and $N_G=1+3N_S(N_S+1)$ moir\'e reciprocal vectors in $N_S$ shells ($N_S=2$ in the example of Fig.~\ref{fig:stacking}), the full matrix has dimension $44N_G$. In a basis labeled by moiré reciprocal lattice vectors $\mathbf G$,
\begin{equation}
  [H_{\ell}(\mathbf k)]_{\mathbf G,\mathbf G'}=
  H_{\ell}^{\mathrm{mono}}(\mathbf k+\mathbf G)\delta_{\mathbf G,\mathbf G'}
  +V^{\ell}_{\mathbf G-\mathbf G'},
  \label{eq:layer_moire_block}
\end{equation}
where $\ell = $WSe$_2$, WS$_2$. 
The inter-layer coupling $T(\mathbf k)$ connects the two layers at the same $\mathbf{G}_j$ and the moir\'e potential $V$ couples nearest-neighbor mBZ within each layer.

\begin{figure*}
    \centering
    \includegraphics[width=\linewidth]{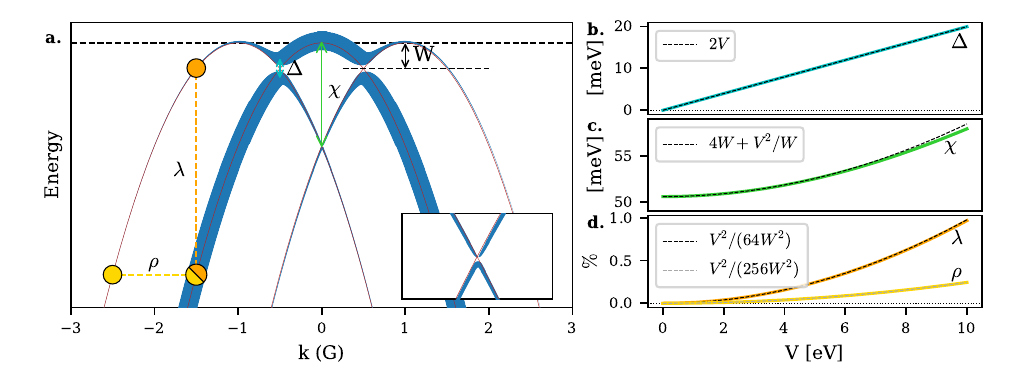}
    \caption{\textbf{a.} 1D three-band model, showing the parabolic main and side bands at $V=0$ (thin red lines) and the hybridized bands at $V\neq0$. The four observables $\Delta$, $\chi$, $\lambda$ and $\rho$ are annotated on the coupled bands. The inset shows a zoom of the side band crossing at $k=0$, with the top band staying fixed and the bottom band lowering its energy for $V\neq0$. \textbf{b.} to \textbf{d.} Numerical evaluation (colored) of the four observables as a function of the moir\'e potential amplitude $V$, compared with the analytical perturbative predictions (black dashed). The numerical and analytical curves agree in the perturbative regime $V\ll \hbar^2G^2/2m$. }
    \label{fig:1D_theory}
\end{figure*}

This is the layer- and orbital-resolved construction used for the complementary analysis of Ref.~\cite{gatti_companion}.


\section{Moir\'e Band Structure and ARPES Signatures} \label{sec:moire_results}

The constructed Hamiltonian contains a rich parameter space -- the inter-layer coupling $w^\alpha$, the orbital dependent moir\'e potential amplitude $V$ and phase $\phi$ and the twist angle -- each of which leaves a distinct imprint on the band structure and on ARPES observables. In this section we first introduce a set of observables that capture how the moir\'e potential modifies the monolayer bands, then develop an analytical understanding of these observables using a simplified 1D model, and finally extend the analysis to the full 2D system, where we also discuss the role of the moir\'e potential and of the twist angle.

\subsection{Moir\'e Band Observables} \label{subsec:observables}

When the moir\'e potential $V$ is switched on, the uncoupled main and side bands hybridize. The resulting modifications can be quantified by a set of observables that are directly accessible to ARPES. In a simplified parabolic 1D model, where we focus on the top valence band and its two nearest side bands, displaced by one moir\'e reciprocal lattice vector $G$, we can observe the signatures introduced by the moir\'e coupling in Fig.~\ref{fig:1D_theory}a. The four observables we track throughout this section are:

\begin{enumerate}
    \item \emph{Band gap} $\Delta=\min_k\big[\epsilon_\text{top}(k)-\epsilon_\text{side}(k)\big]$, the minimum energy separation between the main and side bands along the cut;
    \item \emph{Side-band crossing} $\chi=\epsilon_\text{top}(k=0)-\epsilon_\text{side}(k=0)$, the energy separation of the main band and the side bands crossing below it at the Brillouin-zone center $\Gamma$;
    \item \emph{Spectral weight ratio}, the intensity of the external side band relative to the main band at the same momentum ($\lambda$) and energy ($\rho$). See Appendix~\ref{app:simulated_ARPES} for the definition of ARPES intensity.
\end{enumerate}
Together, these four quantities characterize the most prominent moir\'e-induced changes in the topmost valence band and its replicas.

\subsection{Parabolic 1D Model} \label{subsec:analytic_1D}

To obtain closed-form expressions for the observables introduced above, we employ a minimal 1D three-band model as an analytical toolbox. The main band at momentum $k$ is coupled to two side bands displaced by $\pm G$, with a moir\'e potential of amplitude $V$ and phase $\phi$. The Hamiltonian reads
\begin{equation}
    H=\begin{pmatrix}
        -\hbar^2(k+G)^2/2m&Ve^{i\phi}&0\\
        Ve^{-i\phi}&-\hbar^2k^2/2m&Ve^{i\phi}\\
        0&Ve^{-i\phi}&-\hbar^2(k-G)^2/2m
    \end{pmatrix}\,,
    \label{Eq:Parabolic1DModel}
\end{equation}
where $G=2\pi/a_M$ and $m$ is the effective mass at the top of the valence band. We use realistic parameters from the WSe$_2$/WS$_2$ heterobilayer of Ref.~\cite{gatti_companion}: fitting of the top valence band of the heterobilayer yields an effective mass of $m\simeq 1.19\,m_0$, in stark contrast from the monolayer WSe$_2$ one of $m\simeq 2.51\,m_0$ (see Appendix~\ref{app:effective_mass}). In an aligned WSe$_2$/WS$_2$ heterobilayer the moir\`e length is $a_M\sim76$~\AA, but for the case considered in~\cite{gatti_companion} the twist angle of $\sim2.8^\circ$ yields a moir\'e lattice length of $a_M\sim50$~\AA~(more on this in Sec.~\ref{subsec:twist}). 
This implies $G = \frac{2 \pi}{a_M} = 0.126$~\AA$^{-1}$. We treat $V$ as a perturbation, which is justified since the experimentally extracted moir\'e potential $V$ is of the order of few meV is much smaller than the kinetic energy scale $\hbar^2G^2/2m\sim51$~meV.

In 1D the phase $\phi$ does not enter the band structure, since it amounts to a gauge transformation $V\to Ve^{i\phi}$ that can be absorbed by redefining the relative phases of the side-band basis states. Physically, the choice of $\phi$ changes where in real space the maxima of the potential are positioned. The 1D model can therefore only account for the effects of $V$ and not $\phi$; the latter becomes a physical degree of freedom only once the model is extended to 2D. For $V=0$ the three bands are three identical parabolic bands centered at $k=0$ and $k=\pm G$. Turning on $V$ produces the modifications quantified by the observables of Sec.~\ref{subsec:observables}.

The $0$th order bandwidth of the topmost flat band equals
\begin{align}
    W=\frac{\hbar^2G^2}{8m}.
\end{align}
This defines the quantity $W$, and we find that the side-band crossing at $k=0$ in the unperturbed spectrum lies at energy $\chi_0 = -4W$. We solve the characteristic polynomial of the matrix of Eq.~\eqref{Eq:Parabolic1DModel} perturbatively for small $V$, and obtain the following scaling relations (see Appendix~\ref{app:1Dderivation} for the derivation):
\begin{equation}
\begin{split}
    \Delta &= 2V-\frac{3V^3}{256W^2}+O(V^5) , \\
    \chi &= 4W+\frac{V^2}{W}+O(V^4) , \\
    \lambda &= \frac{V^2}{64W^2}+O(V^4) , \\
    \rho &= \frac{V^2}{256W^2}+O(V^4)\,.
\end{split}
\end{equation}

\begin{figure*}[t]
    \centering
    \includegraphics[width=\linewidth]{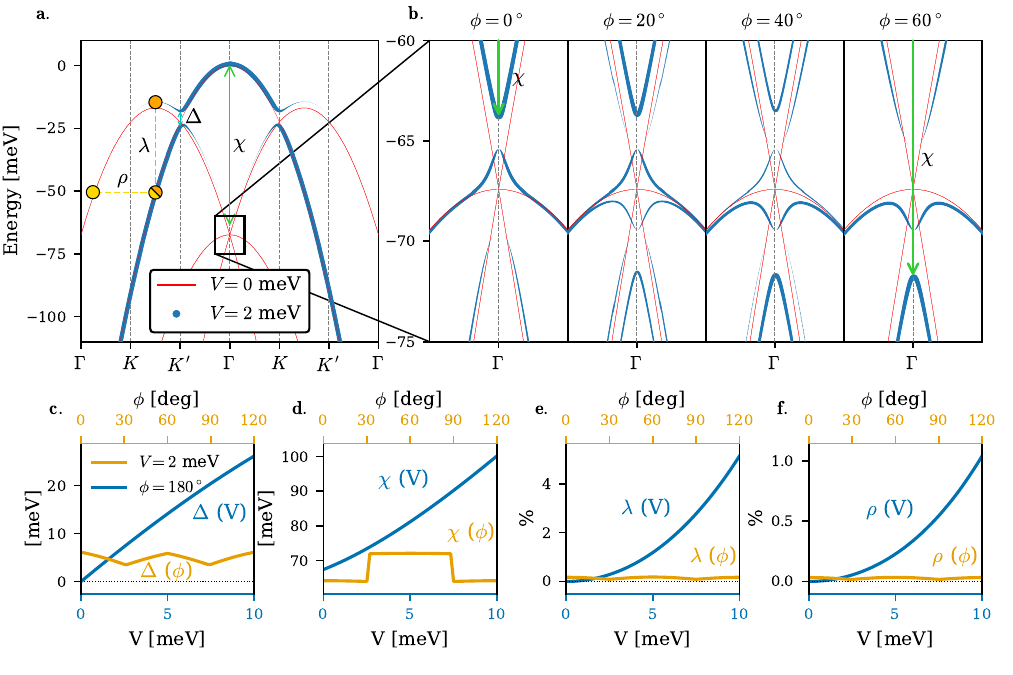}
    \caption{\textbf{a.} 2D moir\'e bands of the aligned WSe$_2$/WS$_2$ heterobilayer along the $\Gamma$--$ K$--$ K'$ path of the mBZ. Red curves: $V=0$, showing the folded monolayer main band and three side replicas that cross it at the mBZ boundary. Blue circles: $V=2$~meV, with marker size proportional to the central-cell weight; turning on $V$ opens a gap at each side-band crossing, pushes the side bands to lower energy at $\Gamma$ (larger $\chi$), and transfers spectral weight from the main band to the replicas. The black box highlights the side-band crossing just below $\Gamma$. \textbf{b.} Zoom on the boxed region for four values of the moir\'e phase, $\phi=0^\circ,20^\circ,40^\circ,60^\circ$: as $\phi$ increases, the spectral weight is transferred from the top side band to the bottom one, with a $120^\circ$ periodicity set by the $C_3$ symmetry of the moir\'e potential. \textbf{c.--f.} The four observables $\Delta$, $\chi$, $\lambda$ and $\rho$ (left to right), plotted versus $V$ (bottom axis) and $\phi$ (top axis). Blue curves: $\phi=180^\circ$ fixed, varying $V$. Orange curves: $V=2$~meV fixed, varying $\phi$. As shown in \textbf{a.}, the weight ratios are considered with respect to the main band at momentum $M$ (halfway between $K$ and $K'$).}
    \label{fig:2D_theory}
\end{figure*}

For $\lambda$ and $\rho$ we consider the ratio between main band at $k=1.5\,G$ and the side bands at the same $k$ and energy, respectively. At $k=0$ the spectrum reorganizes to leading order as follows: the top band shifts up by $V^2/(2W)$, the bottom band shifts down by $V^2/(2W)$, and the middle band stays pinned at $-4W$ (it is the antisymmetric combination of the two side bands, decoupled by symmetry. See inset of Fig.~\ref{fig:1D_theory}a). The gap $\Delta$ grows linearly in $V$ at leading order, with a negative cubic correction that becomes appreciable for small $G$ (large moir\'e unit cell). All three remaining observables $\chi$, $\lambda$ and $\rho$ scale as $V^2$ at leading order. These scalings, summarized in Fig.~\ref{fig:1D_theory}b-d, provide the key analytical input that guides the interpretation of the 2D calculations of Sec.~\ref{subsec:2D_bands} and of the experimental analysis of Ref.~\cite{gatti_companion}.

\subsection{2D Moir\'e Band Structure} \label{subsec:2D_bands}

The full band structure of monolayer WSe$_2$ and WS$_2$ have local valence band maxima at $\Gamma$ and $K/K'$. The structure of the moiré replica bands is the same for each valley, namely: a parabolic hole-like dispersion, with copies induced by the moiré potential. Here we focus on the moiré replica bands arising around the $\Gamma$-point, since here we find the dominant inter-layer coupling. The full TB moiré model of Sec.~\ref{sec:bilayer}, however,  contains many more bands than the minimal 1D model of Sec.~\ref{subsec:analytic_1D}: each of the $44$ layer-resolved orbitals is replicated $N_G=1+3N_S(N_S+1)$ times across the mini-Brillouin zone (mBZ), with $N_S$ the number of mBZ shells. 

Here we therefore focus on the effects of the moir\'e potential on a simplified single band parabolic model around $\Gamma$, with one shell of mini-BZs, $N_S=1$ ($7$ total bands). We diagonalize this model along a high-symmetry path of the BZ; the resulting 2D moir\'e bands are shown in Fig.~\ref{fig:2D_theory}a. Despite the additional bands, the same observables introduced in Sec.~\ref{subsec:observables} continue to describe the relevant physics in a small set of well-defined quantities that can be tracked through the $V$--$\phi$ parameter space.

Fig.~\ref{fig:2D_theory}a shows the 2D moir\'e bands along the $\Gamma$--$K$--$K'$--$\Gamma$ path of the mBZ. This coincides with the $\Gamma$--$K$ path of the monolayer BZ, as will be discussed in more detail in the next section. At $V=0$ (red curves) the spectrum consists of the folded monolayer main band together with its side replicas that cross the main band at the mBZ boundary. Turning on a small $V=2$~meV (blue circles, marker size proportional to the central-cell weight, see Appendix~\ref{app:simulated_ARPES} for the definition) reproduces the three characteristic modifications of the 1D picture: gaps open at each side-band crossing, the side bands are pushed to lower energy at $\Gamma$ so that the side-band crossing distance $\chi$ increases, and spectral weight is redistributed from the main band to the replicas. 

The black box highlights the side-band crossing at $\Gamma$. How the crossing of the six side-bands appear is strongly dependent on the phase $\phi$ of the moiré potential. Fig.~\ref{fig:2D_theory}b shows zooms into the boxed region for four values of the moir\'e phase: $\phi=0^\circ,20^\circ,40^\circ,60^\circ$. The phase $\phi$ breaks the gauge freedom of the 1D model: as $\phi$ increases the spectral weight is transferred from the top side band to the bottom one. The transfer is governed by the $C_3$ symmetry of the moir\'e potential, which forces the band structure to be periodic in $\phi$ with period $120^\circ$: the transformation $\phi\to\phi+120^\circ$ cyclically permutes the three inequivalent mBZ corners that host the side bands, and is therefore a symmetry of the spectrum. Thus up to a 120$^\circ$ freedom, the shape of the side-band crossing at $\Gamma$ is an ARPES observable that can constrain the phase of the moiré potential.

Panels c.--f. in Fig.~\ref{fig:2D_theory} summarize the dependence of the four observables $\Delta$, $\chi$, $\lambda$ and $\rho$ on $V$ (bottom axis) and $\phi$ (top axis). The gap and the weight ratios show small periodic variations with respect to $\phi$ while the side band crossing acquires a clear $\phi$ dependence: it exhibits a sharp jump at the $120^\circ$ periodicity boundary, where the spectral weight switches abruptly between the two side bands. As shown in Fig.~\ref{fig:2D_theory}b, the spectral weight jumps abruptly from the highest-energy side band at the crossing to the lowest one, depending on the value of the phase. Since $\chi$ measures the distance $\Delta E$ from the top valence band to the highest weight band at the crossing, it represents (together with the real space LDOS) the observable which most strongly constrains the value of the moir\'e potential phase in a TMD heterobilayer.

From the behaviors of the observables in Fig.~\ref{fig:2D_theory}c.--f. we can derive similar scalings to the ones obtained in the 1D model for the moir\'e amplitude dependence. The gap scales linearly with $V$, with a coefficient $\sim 2.6$.
Resolving a gap $\Delta$ in ARPES requires an energy broadening $\lesssim\Delta$. Thus for typical broadenings $\gtrsim50$~meV reported thus far in ARPES studies of TMD moir\'e systems~\cite{gatti_companion,gatti_flat_2023,stansbury_visualizing_2021,graham_conduction_2024,pei_observation_2022,deng_nonmonotonic_2025,chen_visualizing_2026}, gaps will only be resolved for larger moir\'e potentials $V\gtrsim 20$~meV. The weight ratios $\lambda$ and $\rho$ scale quadratically as expected, with higher factors with respect to the 1D case: $\sim1/7W^2$ for $\lambda$ and $\sim1/35W^2$ for $\rho$. This can be expected due to the higher coordination of the $2D$ case, which has six nearest-neighbor mBZs instead of two in the $1D$ case. Still, the relative intensities remain quite low, and matrix elements in ARPES results can affect dramatically  the final observed intensities (see Appendix~\ref{app:simulated_ARPES}). What differs most significantly from the 1D prediction is the scaling of $\chi$ which includes both linear and quadratic contributions. We attribute this different scaling to the stronger effect of the moir\'e phase on this observable, as can be seen in the phase dependence of Fig.~\ref{fig:2D_theory}b. Given the high dependence of this observable on the moir\'e potential amplitude and phase, we identify it as the most accurate signal to extract the moir\'e effects from ARPES signals.

\subsection{Twist Angle} \label{subsec:twist}

\begin{figure}[t]
    \centering
    \includegraphics[width=\columnwidth]{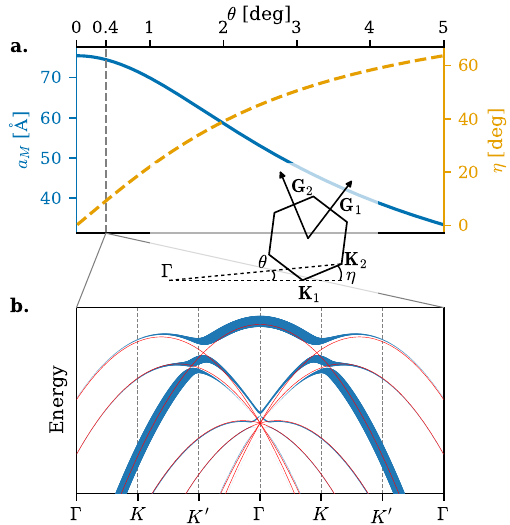}
    \caption{\textbf{a.} Moir\'e length $a_{M}$ (left axis, solid line) and the relative rotation $\eta$ of the moir\'e mini-Brillouin zone with respect to the monolayer BZ (right axis, dashed line), plotted as a function of the inter-layer twist angle $\theta$ for WSe$_2$/WS$_2$. As $\theta$ grows, the moir\'e period shortens, while the mini-BZ rotates very rapidly with respect to the monolayer axes. The inset shows a schematic of the moir\'e supercell and the moir\'e reciprocal vectors $\mathbf{G}_1, \mathbf{G}_2$, illustrating the angle $\eta$ relative to the monolayer axes. \textbf{b.} 2D moir\'e bands along the monolayer high symmetry line for $\theta = 0.4^\circ$, at $V=0$ (red lines) and $V=2$\,meV (blue circles, sized by the central-cell weight). The shorter moir\'e period moves the side replicas further apart, and the relative rotation lifts the degeneracy of side bands that would be equivalent at $\theta=0$. The vertical dashed lines indicate the high symmetry points of the mBZ for $\theta=0$.}
    \label{fig:2D_theta}
\end{figure}

In ARPES experiments, the band dispersion is typically measured along the high-symmetry lines of the top monolayer. The moir\'e mini-Brillouin zone (mBZ) is in general not aligned with the high-symmetry lines of the monolayer Brillouin zone. A finite twist angle $\theta$ between the two layers changes the picture qualitatively, as illustrated in Fig.~\ref{fig:2D_theta}.

In a heterobilayer with lattice lengths $a_1$, $a_2$ and twist angle $\theta$, the single layers $K$ points are located at
\begin{equation}
    \mathbf{K}_{1,2}=\frac{4\pi}{3a_{1,2}}\left(\cos\theta/2,\mp\sin\theta/2\right)
\end{equation}
These form the corners of the mBZ, from which we can derive the moir\'e lattice length
\begin{equation}
    a_M=\frac{a_{1}\, a_{2}}{\sqrt{{a_{1}^2+a_{2}^2-2\,a_{1}\,a_{2}\cos \theta}}}.
    \label{eq1}
\end{equation}

Two main consequences of a non-zero twist angle in a heterobilayer are visible in the figure. First, the moir\'e period shortens as $\theta$ grows, the mini-BZ expands and the side replicas move further apart in momentum. Second, because the lattice constants of WSe$_2$ and WS$_2$ are different, the moir\'e reciprocal vectors are not in general aligned with either monolayer's high-symmetry directions. The relative rotation of the mBZ with respect to the monolayer BZs is measured by an angle $\eta$ which is the angle of the $\mathbf{K_2}-\mathbf{K_1}$ vector, and is given by
\begin{equation}
\eta=\arctan\left(-\frac{a_1+a_2}{a_1-a_2}\tan\frac{\theta}{2}\right) .
    \label{eq2}
\end{equation}
This angle varies very rapidly with $\theta$: in WSe$_2$/WS$_2$ $\eta\sim 30^\circ$ already for $\theta = 2^\circ$.

The practical consequence of the misalignment is that the nearest replica bands which would superimpose along the $\Gamma$--$K$ path for $\theta = 0$ become non-degenerate, leading to a splitting of these bands. This affects both the moir\'e-induced gap -- which now appears at inequivalent positions along the cut -- and, most importantly, the position of the side bands with respect to the main bands. As a result, the apparent moir\'e band structure measured along a fixed monolayer high-symmetry direction can differ qualitatively from the corresponding moir\'e band structure computed in the mBZ coordinates (as in Fig.~\ref{fig:2D_theory}a): the same replica band that lies below the main band at one cut may sit above it at another.

The detailed effects of a twist angle are strongly system-dependent (lattice mismatch, orientation of the cut, range of $V$ and $\phi$). We therefore limit the discussion here to a qualitative description; quantitative predictions require a full parameter sweep for the specific sample geometry. The overall conclusion is that the twist angle is a parameter that must be taken seriously when interpreting ARPES data, as it can affect the band shape dramatically already at small angles. Low energy electron diffraction experiments can be used to independently probe the moir\'e unit cell and thus the twist angle between the layers, as was done in Ref.~\cite{gatti_companion}.


\section{Discussion and Conclusions} \label{sec:discussion}

We have developed a multi-orbital tight-binding framework for WSe$_2$/WS$_2$ heterobilayers that quantitatively bridges monolayer ARPES data and moir\'e bilayer observables. The work establishes three concrete results. \emph{(i)} The 11-orbital tight-binding parameters for WSe$_2$ and WS$_2$ provide an improved description of the experimental valence-band structure along the full $\Gamma$--$K$--$M$ path and yield the correct orbital composition at the high-symmetry points (Sec.~\ref{sec:monolayer}). \emph{(ii)} A perturbative analysis of a minimal 1D moir\'e model provides closed-form scaling relations for the four observables that characterize the moir\'e physics: $\Delta \propto V$ at leading order, and $\chi, \lambda, \rho \propto V^2$ (Sec.~\ref{subsec:analytic_1D}). \emph{(iii)} The analysis of a 2D parabolic model identifies the side band crossing distance as the main experimental measure of the moir\'e potential in ARPES experiments.

The combined use of ARPES and a local real space probe is particularly informative. As argued in Sec.~\ref{subsec:interlayer}, the parallel and antiparallel stackings have distinct real space symmetries ($C_6$ vs $C_3$) but identical ARPES band structures; only a real space LDOS measurement can break this degeneracy by directly imaging the inequivalent high-symmetry sites of the moir\'e cell. The matching of the simulated $\chi$ observable in Fig.~\ref{fig:2D_theory}d to the corresponding EDC peak positions in the complementary ARPES study~\cite{gatti_companion} yields a direct, quantitative determination of $(V, \phi)$ for the WSe$_2$/WS$_2$ system.

Several limitations of the present approach should be kept in mind when comparing to experiment. \emph{(a)} The ARPES intensity is computed within the plane-wave final-state approximation of Appendix~\ref{app:simulated_ARPES}, which discards polarization, helicity, and photon-energy dependence of the matrix elements; this approximation is known to break down in systems with strong orbital interference, where actual ARPES measurements may result in spurious $k \to -k$ asymmetries. \emph{(b)} The monolayer fit constrains only the valence bands; the conduction band enters only through the soft constraints $\mathcal{C}_4$ and $\mathcal{C}_5$, so the conduction-band part of the bilayer spectrum carries irreducible uncertainty. \emph{(c)} The 43-parameter 11-orbital model is over-complete relative to the 2--6 valence bands typically available in ARPES, and multiple parameter sets can yield comparably good fits; the orbitally-resolved constraints $\mathcal{C}_2$ and $\mathcal{C}_3$ partially break this degeneracy but do not eliminate it. \emph{(d)} The 1D perturbative picture breaks down once $V \sim \hbar^2G^2/(2m)$. \emph{(e)} Lattice relaxation and strain --- known to modify the effective moir\'e potential quantitatively in real samples --- are not included.

Several directions are natural extensions of the present work.
\begin{itemize}
    \item \emph{Other TMD heterobilayers.} The framework is straightforward to generalize to MoSe$_2$/WSe$_2$, MoS$_2$/WS$_2$ and related families, where the lattice mismatch, spin-orbit strengths, and moir\'e potentials differ quantitatively. The same parameter-extraction procedure can then be applied to ARPES data on these systems, providing a systematic comparison across the TMD family.
    \item \emph{Full ARPES matrix elements.} Going beyond the plane-wave approximation to include the explicit final-state wavefunction would capture polarization-dependent selection rules and the orbital interference effects responsible for the $k \to -k$ asymmetries observed experimentally; it would also make the framework directly comparable to circular-dichroism ARPES data that probe the spin-valley structure of the moir\'e bands. Having an agreement between theoretical and ARPES intensities would give further observables ($\lambda$ and $\rho$ in Sec.~\ref{subsec:observables}) to constrain the moir\'e effects.
    \item \emph{LDOS and the P/AP stacking.} A quantitative comparison of the computed LDOS maps with STM/STS measurements provides the missing handle on the parallel vs antiparallel stacking configuration, which ARPES alone cannot distinguish (Sec.~\ref{subsec:interlayer}). The real space LDOS can also be used to constrain the moir\'e potential phase, as discussed in Ref.~\cite{gatti_companion}.
\end{itemize}

In summary, we provide a quantitative framework for the analysis of ARPES data on WSe$_2$/WS$_2$ heterobilayers. The framework makes the moir\'e potential parameters $(V, \phi)$ directly accessible to experiment and offers a clear path toward the systematic study of correlated phases and of the broader family of TMD moir\'e systems.

\section*{Acknowledgments}

We thank Christophe Berthod for valuable discussions.
This work was supported by the Swiss National Science Foundation through Starting Grant No. TMSGI2\_211296.
Computational resources were provided by the Mafalda cluster at the DQMP, University of Geneva.

The data and code that support the findings of this study are openly available in the Yareta repository~\cite{rossi_yareta_2026}.


\appendix

\section{Monolayer Fitting Results} \label{app:monolayerParameters}

In Fig.~\ref{fig:parametersMonolayer} we report the resulting parameters obtained from our fitting procedure for both materials. These are the parameters used to obtain Figs.~\ref{fig:monolayerWSe2}--\ref{fig:monolayerWS2} in the main text. The $43$ parameters are divided into four categories: the first $7$ are $\epsilon$ parameters. These refer to the onsite orbital energies. The parameters $t^{\text{nn}}$ represent hopping between M and X at first nearest neighbor, denoted as $t^{(5)}$ in~\cite{fang_ab_2015}. The parameters $t_{\text{XX}}$ and $t_{\text{MM}}$ represent the hopping between X--X and M--M orbitals ($t^{(1)}$ in~\cite{fang_ab_2015}), while $t^{\text{nnn}}$ represents hopping between M and X at next nearest-neighbor ($t^{(6)}$ in~\cite{fang_ab_2015}; see Fig.~\ref{fig:monolayerWSe2}b). Symmetry relations which allow us to restrict to this smaller set of parameters are described in Ref.~\cite{fang_ab_2015}.

In our numerical minimization we use $91$ k-points in the $\Gamma$--$K$--$M$ path, with bounds to the different category of parameters given in Fig.~\ref{fig:parametersMonolayer}. The data points we consider for comparison are reported in panels d of Figs.~\ref{fig:monolayerWSe2}--\ref{fig:monolayerWS2}. 

The best constraint constants $K$ values obtained are reported in Tab.~\ref{tab:fit_values}, together with the final function $\mathcal{F}$ and the $\chi^2$. 
The monolayer ARPES data and the fitting code that reproduce the analysis in this appendix are openly available in the Yareta repository~\cite{rossi_yareta_2026}.

\begin{table}[h]
\centering
\begin{tabular}{c|cccccccc}
\hline
 & $K_1$ & $K_2$ & $K_3$ & $K_4$ & $K_5$ & $K_6$ & $\mathcal{F}$ & $\chi^2$ \\
\hline
WSe$_2$ & $10^{-4}$ & $0.13$ & $0.005$ & $1$ & $0.01$ & $5$ & $5.02\times10^{-3}$ & $8.41\times10^{-4}$\\
WS$_2$  & $0$ & $0.125$ & $0.011$ & $1$ & $0.01$ & $5$ & $1.62\times10^{-3}$ & $1.99\times10^{-4}$\\
\hline
\end{tabular}
\caption{Fit parameters and results for WSe$_2$ and WS$_2$.}
\label{tab:fit_values}
\end{table}

\section{Simulated ARPES Spectra} \label{app:simulated_ARPES}

Angle-resolved photoemission spectroscopy probes the one-electron removal spectral function. The transition probability for an optical excitation between an $N$-electron ground state and a one-photoelectron final state~\cite{moser_experimentalists_2017} can be expressed as
\begin{equation}
	w_{if}=\sum_{\mathbf{k}}|M_{\mathbf{k}_f,\mathbf{k}}|^2A^-(\mathbf{k},\omega)
\end{equation}
with matrix elements $M_{\mathbf{k}_f,\mathbf{k}}$ and the removal spectral function $A^-$. The matrix elements depend on the initial and final states as well as on the experimental setup,
\begin{equation}
	M_{\mathbf{k}_f,\mathbf{k}}=-i\frac{\hbar e}{mc}\langle \Psi_{\mathbf{k}_f}|e^{i\mathbf{k}_{h\nu}\cdot\mathbf{r}}\mathbf{\epsilon}\cdot\hat{\mathbf{p}}|\Psi_{\mathbf{k}}\rangle\,,
\end{equation}
where $\mathbf{\epsilon}$ is the incident light polarization, $\mathbf{k}_{h\nu}$ the incident photon momentum, $\hat{\mathbf{p}}=-i\hbar\nabla$ the momentum operator, and $\Psi_{\mathbf{k}}$, $\Psi_{\mathbf{k}_f}$ the initial and final states. In principle the matrix elements depend on the light polarization (helicity), the photon energy, and other experimental parameters~\cite{moser_experimentalists_2017}. For the purpose of connecting our model to ARPES data, we adopt the commonly used approximation of describing the photoelectron final state as a plane wave. Within this approximation the ARPES spectral weight of band $n$ at momentum $\mathbf{k}$ reduces to the squared overlap of the eigenstate with the central-mBZ orbital $|0,\mathbf{k}\rangle$, convolved with a Lorentzian that accounts for the finite experimental resolution in energy and momentum:
\begin{equation}
	w^n_{\mathbf{k}}=\left|\langle \psi_{\mathbf{k}}^n |0,\mathbf{k}\rangle\right|^2\,
	\frac{\eta/\pi}{(E-\epsilon_n)^2+\eta^2}\,,
\end{equation}
with energy broadening $\eta\sim60$\,meV and a momentum broadening of $\sim0.1$\,\AA$^{-1}$~\cite{nunn_arpes_2023}.

Using the eigenstates of the moir\'e bilayer Hamiltonian in this plane-wave approximation, we compute simulated ARPES intensity maps as a function of $V$ and $\phi$. 

\section{Effective mass} \label{app:effective_mass}
\begin{figure}[h]
    \centering
    \includegraphics[width=\linewidth]{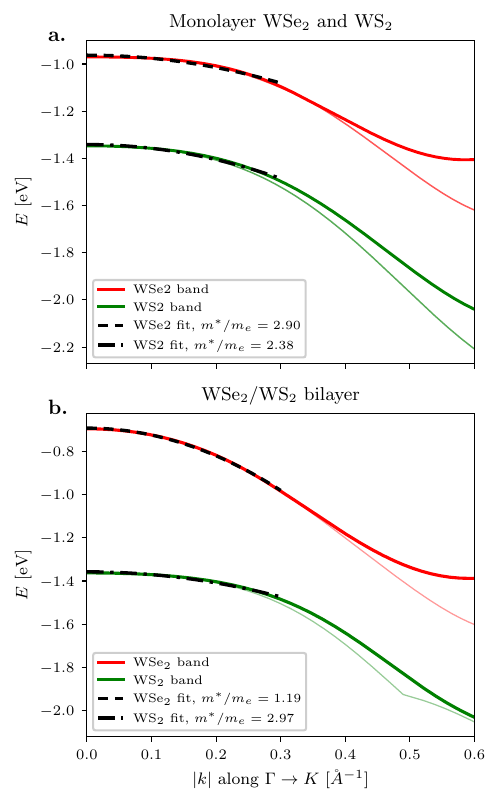}
    \caption{Fitting of top valence bands at $\Gamma$ for WSe$_2$ and WS$_2$ both in the monolayer (a) and heterobilayer (b). The fit range is $0.3$~\AA$^{-1}$ from $\Gamma$. Inter-layer coupling values for the bilayer were taken from~\cite{gatti_companion}.}
    \label{fig:effective_mass}
\end{figure}
We extract the effective mass of the states at $\Gamma$ of the two layers by fitting with a parabolic form the top valence band. The results in Fig.~\ref{fig:effective_mass}a show the parabolic fitting of the WSe$_2$ and WS$_2$ monolayer bands, as computed from our tight-binding model. As explained the main text though, the bilayer bands are particularly affected close to the $\Gamma$-point due to the high occupancy of out-of-plane orbitals. This results in a different effective mass in the bilayer. In Fig.~\ref{fig:effective_mass}b we extract the effective mass of WSe$_2$ and WS$_2$ from the top valence band of the bilayer at $\Gamma$. These bands are the result of the inclusion of the inter-layer coupling between $d_{z^2}$ and $p_z$ orbitals in the two layers, by using the full $44$-orbitals model. In particular, we use $w_1^{p_z}=-1.22$~eV, $w_2^{p_z}=-0.169$~eV, $w_1^{d_{z^2}}=0.46$~eV and $w_2^{d_{z^2}}=0.021$~eV  as described in Ref.~\cite{gatti_companion}. We see a concrete change in the effective mass of the two layers, with WSe$_2$ going from $\sim2.5\,m_e$ to $\sim1.2\,m_e$ and the WS$_2$ from $\sim2.1\,m_e$ to $\sim2.6\,m_e$.

\section{1D Perturbative Derivation of the Moir\'e Observables} \label{app:1Dderivation}

This appendix gives the derivations of the four perturbative scalings quoted in Sec.~\ref{subsec:analytic_1D} for the observables $\Delta$, $\chi$, $\lambda$ and $\rho$. Throughout the appendix we treat $V$ as a small parameter compared to the kinetic-energy scale $\hbar^2G^2/(2m)$ of the moir\'e replica system.

\subsection*{Hamiltonian and units}

In the plane-wave basis $\{|k-G\rangle,|k\rangle,|k+G\rangle\}$ spanned by the unperturbed top valence band and its two nearest moir\'e replicas, the three-band Hamiltonian of Sec.~\ref{subsec:analytic_1D} reads
\begin{equation*}
\begin{split}
    H(k)=&-\frac{\hbar^2}{2m}\begin{pmatrix}(k+G)^2&0&0\\0&k^2&0\\0&0&(k-G)^2\end{pmatrix}\\
    &\hspace{3cm}+V\begin{pmatrix}0&e^{i\phi}&0\\e^{-i\phi}&0&e^{i\phi}\\0&e^{-i\phi}&0\end{pmatrix},
\end{split}
\end{equation*}
with $G=2\pi/a_\text{moir\'e}$. In 1D the phase $\phi$ is a gauge degree of freedom: the diagonal unitary $U=\mathrm{diag}(1,e^{-i\phi},e^{-2i\phi})$ removes the phases from the off-diagonals and leaves the spectrum invariant. We therefore set $\phi=0$ in what follows, and quote all energies in units of
\begin{equation*}
    W\equiv\frac{\hbar^2 G^2}{8 m}\,,
\end{equation*}
so that the unperturbed energies become $E_n^{(0)}(k)=-4W\,(k/G+n)^2$. At the two momenta relevant for the observables the unperturbed spectrum is $(E_{-1}^{(0)},E_0^{(0)},E_{+1}^{(0)})=(-W,-W,-9W)$ at the mini-BZ edge $k=G/2$ and $(-4W,0,-4W)$ at $\Gamma$. The parameter $W$ sets the natural perturbative scale: it is the $0$th order bandwidth.

\subsection*{Band gap \texorpdfstring{$\Delta$}{Δ} at the mini-BZ edge}

At $k=G/2$ the two upper bands of $H$ are degenerate at energy $-W$, so a non-degenerate series expansion is not directly applicable. The simplest route is to expand the characteristic polynomial of the resulting $3\times 3$ matrix in powers of $V$ and match a series ansatz $\lambda_\pm=-W+\sum_{n\ge 1}c_n^\pm V^n$ order by order. The first few coefficients are
\begin{equation*}
    c_1^\pm=\pm 1,\qquad c_2^\pm=-\frac{1}{16W},\qquad c_3^\pm=\mp\frac{3}{512W^2}\,,
\end{equation*}
showing that the two branches share the same $c_2$ (no splitting at second order) and that the splitting first appears linearly in $V$ from the level repulsion of the degenerate pair. Taking the difference between the two branches yields the band gap at the mBZ edge,
\begin{equation}
    \boxed{\;\Delta\equiv\lambda_+-\lambda_-=2V-\frac{3V^3}{256W^2}
    +\mathcal{O}(V^5)}
    \label{eq:1D_gap_perturb}
\end{equation}
The leading term $2V$ is the textbook level repulsion of the two degenerate unperturbed states coupled by $V$. The cubic correction $-3V^3/(256W^2)$ arises from the virtual coupling to the lower band at $-9W$ and lowers the gap below the linear estimate.

\subsection*{Side-band crossing \texorpdfstring{$\chi$}{χ} at \texorpdfstring{$\Gamma$}{Γ}}

At $k=0$ the unperturbed spectrum is doubly degenerate, with $|k-G\rangle$ and $|k+G\rangle$ at energy $-4W$ and the unpaired $|k\rangle$ at $0$. The Hamiltonian
\begin{equation*}
    H(k=0)=\begin{pmatrix}-4W&V&0\\V&0&V\\0&V&-4W\end{pmatrix}
\end{equation*}
commutes with the particle-exchange operator $P:|1\rangle\leftrightarrow|3\rangle$, so the symmetric and antisymmetric combinations of the two degenerate states are exact eigenstates of the full Hamiltonian. The antisymmetric combination $(|1\rangle-|3\rangle)/\sqrt{2}$ carries no weight on the central state and remains pinned at $E=-4W$ for all $V$: it decouples by symmetry from the perturbation (see inset of Fig.~\ref{fig:1D_theory}a). The remaining $2\times 2$ block, spanned by $\{|2\rangle,(|1\rangle+|3\rangle)/\sqrt{2}\}$, reads
\begin{equation*}
    \tilde H=\begin{pmatrix}0&\sqrt{2}\,V\\ \sqrt{2}\,V&-4W\end{pmatrix}\,,
\end{equation*}
with eigenvalues $E_\pm=-2W\pm\sqrt{4W^2+2V^2}$. Expanding the square root in powers of $V^2/W^2$,
\begin{align*}
    E_+&=\phantom{-4W+}\,\frac{V^2}{2W}-\frac{V^4}{16W^3}+\mathcal{O}(V^6),\\
    E_-&=-4W-\frac{V^2}{2W}+\frac{V^4}{16W^3}+\mathcal{O}(V^6).
\end{align*}
The side-band crossing $\chi=E_+-E_-$ therefore reads
\begin{equation}
    \boxed{\;\chi=4W+\frac{V^2}{W}-\frac{V^4}{8W^3}+\mathcal{O}(V^6)}
    \label{eq:1D_chi_perturb}
\end{equation}
The unperturbed value $4W$ is the bare band separation; the $V$-dependent part $\chi-4W=V^2/W+\mathcal{O}(V^4)$ is the perturbation-theory result quoted in Sec.~\ref{subsec:analytic_1D}. The leading scaling is quadratic because the symmetric--antisymmetric splitting of the lower pair is exact (zero to all orders), leaving $V^2/W$ as the only energy scale available at second order.

\subsection*{Spectral weight ratios \texorpdfstring{$\lambda$}{λ} and \texorpdfstring{$\rho$}{ρ}}

The remaining two observables track how the spectral weight of the unperturbed main band leaks into the side bands. They are obtained from the first-order Rayleigh--Schr\"odinger correction to the eigenvectors,
\begin{equation*}
    \langle\phi_m|\psi_n^{(1)}\rangle=\frac{V_{mn}}{E_n^{(0)}-E_m^{(0)}}\,,\qquad m\neq n,
\end{equation*}
so that the leading off-diagonal weight is $w_{mn}=V_{mn}^2/(E_n^{(0)}-E_m^{(0)})^2$ and the diagonal weight is depleted by probability conservation, $w_{nn}=1-\sum_{m\neq n}w_{mn}$. The two observables differ only by the momentum at which the ratio is evaluated.

\emph{Same-momentum weight ratio $\lambda$.} At $k=\pm 1.5\,G$ the unperturbed energies are $(-W,-9W,-25W)$, so the gaps from the main band $|2\rangle$ to the side bands $|1\rangle$ and $|3\rangle$ are $8W$ and $16W$, respectively. The first-order amplitude for $|2\rangle$ to mix into the closest side band $|1\rangle$ is $V/(-8W)$, hence
\begin{equation*}
\begin{split}
    \lambda\equiv\frac{w_{12}}{w_{22}}&=\frac{V^2/(8W)^2}{1-V^2/(8W)^2-V^2/(16W)^2}+\mathcal{O}(V^6)\\
    &=\frac{V^2}{64W^2}+\frac{5V^4}{16384W^4}+\mathcal{O}(V^6)
\end{split}
\end{equation*}
The leading factor $V^2/(64W^2)=(V/8W)^2$ is the squared mixing amplitude to the closest band; the second term in the denominator encodes the depletion of the diagonal weight from the second side band. The leading order is the clean analytical result used in Sec.~\ref{subsec:analytic_1D},
\begin{equation}
    \boxed{\;\lambda=\frac{V^2}{64W^2}+\mathcal{O}(V^4)}
\end{equation}

\emph{Same-energy weight ratio $\rho$.} At the crossing of the main band with a side band (e.g.\ $k=2.5\,G$, where the basis states $|1\rangle$ at $-9W$ and $|2\rangle$ at $-25W$ are degenerate) the relevant energy gap is $16W$, twice that of $\lambda$. The same machinery gives
\begin{equation}
    \boxed{\;\rho=\frac{V^2}{256W^2}+\mathcal{O}(V^4)}
    \label{eq:rho}
\end{equation}
The factor-of-four suppression relative to $\lambda$, $\rho/\lambda=1/4$, is the direct fingerprint of the parabolic dispersion: the side band that sits at the same energy as the main band lies twice as far in the unperturbed spectrum, and hence mixes in quadratically less.

\subsection*{Implementation and cross-checks}

All derivations in this appendix use \textit{Mathematica} notebooks available in the Yareta repository~\cite{rossi_yareta_2026}. Numerical cross-checks against the implementation are also documented there. We evaluated all four observables on a grid of $V$ values for the realistic WSe$_2$/WS$_2$ parameters ($G=0.1257$\,\AA$^{-1}$, $m=1.19\,m_0$) and overlay the analytic curves of Eqs.~\eqref{eq:1D_gap_perturb} to \eqref{eq:rho} in Fig.~\ref{fig:1D_theory}b--d.

\newpage
\bibliographystyle{myapsrev}
\bibliography{bib_moire}

\end{document}